\documentclass[twocolumn]{aastex701}

\journalinfo{}

\begin{document}

\title{Impact of Parasitic Modes in Two-Dimensional Magnetorotational Instability at High Reynolds Numbers}

\author[orcid=0000-0003-4821-3120]{Liang Wang}
\affiliation{Center for Space Physics and Department of Astronomy, Boston University, Boston, MA 02215, USA}
\email[show]{wang0734@bu.edu}

\author[orcid=0000-0002-8990-094X]{Chuanfei Dong}
\affiliation{Center for Space Physics and Department of Astronomy, Boston University, Boston, MA 02215, USA}
\affiliation{School of Natural Sciences, Institute for Advanced Study, Princeton, NJ 08540, USA}
\email[show]{dcfy@bu.edu}

\author[orcid=0000-0001-5603-1832]{James M. Stone}
\affiliation{School of Natural Sciences, Institute for Advanced Study, Princeton, NJ 08540, USA}
\affiliation{Department of Astrophysical Sciences, Princeton University, Princeton, NJ 08544, USA}
\email{jmstone@ias.edu}

\author[orcid=0000-0003-0709-7848]{Muni Zhou}
\affiliation{Department of Physics and Astronomy, Dartmouth College, Hanover, NH 03755, USA}
\email{Muni.Zhou@dartmouth.edu}


\begin{abstract}

The magnetorotational instability (MRI) generates channel flows whose disruption can produce thin current sheets, plasmoids, and vortices. We examine how these structures affect angular momentum transport using two-dimensional, zero-net-flux shearing-box MHD simulations with explicit resistivity and viscosity. At high magnetic Reynolds number, current sheets fragment into plasmoid chains and the magnetic spectrum develops a transient range near $k^{-2.2}$ before softening at later times. Increasing resistivity suppresses this fine structure and reduces the late-time stresses; changing viscosity at fixed high magnetic Reynolds number has a weaker effect over our parameter range. Despite large changes in morphology, the initial peak Maxwell and Reynolds stresses remain within approximately one order of magnitude across a baseline resolution sequence from $128^2$ to $8192^2$. The Maxwell and Reynolds stresses, normalized by the magnetic and fluctuation kinetic energies, respectively, show approximately constant stages during nonlinear evolution. Where these plateaus persist, their levels are broadly similar across resolutions, while their duration remains sensitive to resolution. Stronger resistivity shortens this stage, whereas increasing viscosity at fixed low resistivity retains the broad baseline behavior. These findings suggest that approximate initial peak stresses and normalized stress levels during plateaus require less resolution than detailed current-sheet morphology.

\end{abstract}



\section{Introduction}

The magnetorotational instability (MRI) is widely recognized as a
central mechanism for angular momentum transport in sufficiently ionized,
differentially rotating disks. A key route through which the MRI approaches
nonlinear saturation is the growth of channel flows, composed of vertically
stacked, counter-streaming layers with alternating magnetic polarity
\citep{Balbus1991,Goodman1994}. In the local incompressible limit, these
channels are exact nonlinear solutions of the magnetohydrodynamic (MHD)
equations and, in principle, can grow without bound. The corresponding
viscous and resistive channel solutions were analyzed by
\citet{PessahChan2008}. They do not by
themselves represent the sustained turbulent state, however. Instead,
their growth provides the free energy for secondary, parasitic instabilities
that disrupt the channels and drive the transition toward turbulence.

Two classes of parasitic instabilities provide especially clear routes
to channel disruption. Kelvin--Helmholtz (KH, or type-I) modes feed
on the velocity shear between counter-moving channels, while tearing
(or type-II) modes feed on the current sheets associated with magnetic
field reversals \citep{Goodman1994,Latter2009,Pessah2009,Pessah2010}.
These instabilities intensify as the channel amplitude increases
and can eventually disrupt the channels and limit MRI growth
\citep{MiravetTenes2025}. Existing studies
have primarily emphasized KH-type modes and their role in disrupting
channel flows \citep{Rembiasz2016a,Rembiasz2016b}, but the tearing
route becomes increasingly relevant
when the channel current sheets are thin and the effective resistivity
is small.

At large Lundquist number, $S=L v_A/\eta$, tearing-active current
sheets can enter the plasmoid-unstable regime. Here $L$ is a characteristic
length scale, $\eta$ is the magnetic diffusivity, and
$v_A=B/\sqrt{\rho}$ is the Alfv\'en speed. In this regime, high-aspect-ratio current
sheets fragment into chains of magnetic islands or flux ropes,
enabling rapid, intermittent reconnection
\citep{loureiroInstabilityCurrentSheets2007,bhattacharjeeFastReconnectionHighLundquistnumber2009,huangScalingLawsResistive2010}.
In MHD turbulence, plasmoid-mediated reconnection can alter intermittency,
modify spectral slopes, and enhance energy transfer to small scales
\citep{dongRolePlasmoidInstability2018a,dongReconnectiondrivenEnergyCascade2022}.
Within the MRI context, channel flows naturally stretch embedded current
sheets to high aspect ratios, potentially allowing tearing-mediated
channel disruption to develop further into plasmoid-rich reconnection.
In this numerical survey, we characterize the runs using the global
magnetic Reynolds number $\mathrm{Rm}=UL/\eta$, with $U$ being a characteristic speed. The
Lundquist and magnetic Reynolds numbers share the same $\eta^{-1}$
dependence, though they are not interchangeable. The plasmoid instability
depends not only on resistive diffusion but also on viscosity, which can reduce
its growth rate \citep{comissoViscoResistivePlasmoid2016}. In this work, we
characterize viscous effects using the viscous Reynolds number $\mathrm{Re}=UL/\nu$,
where $\nu$ is the kinematic viscosity.

These considerations motivate a key question for the regime with
$\mathrm{Rm},\mathrm{Re}\gg1$:
do plasmoid-rich current sheets and the associated
vortices mainly alter the local morphology and statistics of channel
disruption, or do they also qualitatively change the domain-integrated
angular momentum transport?
If these plasmoid-rich structures significantly modify transport,
numerical models must either resolve their dynamics or model their effects
to yield reliable accretion rates.

Addressing this problem with direct numerical simulations remains
challenging. Previous three-dimensional (3D) shearing-box studies examined
MRI saturation, sustainment, and transport using explicit resistivity
and/or viscosity across ranges of
$\mathrm{Re}$, $\mathrm{Rm}$, and $\mathrm{Pm}=\mathrm{Rm}/\mathrm{Re}$
\citep{Fleming2000,Fromang2007II,Lesur2007,Simon2009,
Meheut2015,Minoshima2015}. For example, in a
3D zero-net-flux study at fixed $\mathrm{Pm}=4$,
\citet{fromangMHDSimulationsMagnetorotational2010} increased $\mathrm{Re}$
and $\mathrm{Rm}$ together and found little systematic change in the mean
stress, while magnetic energy shifted toward smaller scales over the same
sequence. More recently, in a 3D net-vertical-flux simulation,
\citet{Kawazura2024} identified localized plasmoid chains in the final
high-resolution stage, which used a refined
$8192\times8192\times4096$ grid and lasted about $0.8\Omega^{-1}$.
However, they did not report directly comparable physical
values of $\mathrm{Rm}$ and $\mathrm{Re}$ or measure angular momentum
transport over a sufficiently long duration. More broadly, most prior
studies
of MRI parasitic instabilities have
operated at moderate Reynolds numbers, insufficient to capture fully
developed plasmoid dynamics in 2D or multiscale flux-rope
evolution in 3D. The
difficulty is more pronounced in 3D, where computational
constraints often limit both resolution and duration, restricting access
to asymptotic high-$\mathrm{Rm}$ and high-$\mathrm{Re}$ behavior while sustaining
fully developed turbulence.

In this work, we use high-resolution two-dimensional (2D) zero-net-flux
MHD simulations in the radial-vertical plane as a controlled testbed for
this problem.
This setup is not a substitute for sustained 3D MRI
turbulence: MRI turbulence does not self-sustain over long times
in this 2D zero-net-flux configuration, and the model excludes
non-axisymmetric KH modes, 3D secondary instabilities,
and dynamo action. The 2D configuration permits resolutions high
enough to resolve plasmoid-rich current sheets while reaching the large
$\mathrm{Rm}$ and $\mathrm{Re}$ values considered here. Our results should therefore be
interpreted as a controlled test of channel disruption and transport
response in the 2D zero-net-flux configuration. Within this setting, the
initial peak stresses retain order-of-magnitude consistency across a wide
resolution range despite substantial changes in the current-sheet structure.
We further find sustained intervals of nearly
constant normalized transport stresses, whose mean levels vary much less with
resolution than their durations.

\section{Description of Numerical Simulations}\label{sec:simulations}

We use the performance-portable AthenaK framework \citep{Stone2026}
to carry out a suite
of local shearing-box, isothermal MHD simulations in the 2D
radial-vertical domain. In our coordinate system, $x$, $y$, and
$z$ correspond to the radial, vertical, and azimuthal directions,
respectively. This differs from the conventional 3D disk
notation, where $z$ often denotes the vertical direction and $y$ the
azimuthal direction.

The simulations solve the isothermal MHD equations in a local frame
rotating at angular frequency $\Omega_{0}$. The rotation vector is along
$\hat{y}$ and the background Keplerian shear is
$\mathbf{v}_{K}=-q_{{\rm shear}}\Omega_{0}x\,\hat{z}$. In the code units
used below, the magnetic permeability is unity. Here $\mathbf{v}$ denotes
the full velocity in the rotating frame. The governing equations may be
written as
\begin{eqnarray}
\frac{\partial \rho}{\partial t}+\nabla\cdot(\rho\mathbf{v}) &=& 0,
\nonumber \\
\frac{\partial(\rho\mathbf{v})}{\partial t}
+\nabla\cdot\mathbf{F}_{\rm MHD}
&=& \rho\left(2\Omega_{0}v_{z}
+2q_{{\rm shear}}\Omega_{0}^{2}x\right)\hat{x}
\nonumber \\
&&{} -2\rho\Omega_{0}v_{x}\hat{z}
+\nabla\cdot\tau,
\nonumber \\
\frac{\partial \mathbf{B}}{\partial t}
&=& \nabla\times\left(\mathbf{v}\times\mathbf{B}
-\eta\mathbf{J}\right),
\label{eq:mhd}
\end{eqnarray}
where $\partial/\partial z=0$ in the present 2D calculations,
$p=c_{s}^{2}\rho$ with $c_{s}$ the isothermal sound speed,
$\mathbf{J}=\nabla\times\mathbf{B}$, and
$\mathbf{F}_{\rm MHD}=\rho\mathbf{v}\mathbf{v}-\mathbf{B}\mathbf{B}
+(p+B^{2}/2)\mathbf{I}$. AthenaK uses constrained transport to enforce
the divergence-free constraint on the magnetic field. The viscous stress tensor is
\begin{eqnarray}
\tau_{ij} &=& 2\rho\nu\left(S_{ij}
-\frac{1}{3}\delta_{ij}\nabla\cdot\mathbf{v}\right),
\nonumber \\
S_{ij} &=& \frac{1}{2}\left(\partial_j v_i+\partial_i v_j\right).
\label{eq:viscous-stress}
\end{eqnarray}
The equation of state is isothermal, so no total-energy equation is
evolved. We nevertheless use the explicit dissipative terms to compute
diagnostic heating rates, $Q_{\eta}=\eta|\mathbf{J}|^{2}$ and
$Q_{\nu}=\tau_{ij}\partial_j v_i$, from the simulation outputs.

All simulations are performed in the $x$-$y$ plane (radial-vertical),
with shearing box conditions applied on the $\hat{x}$ (radial) boundaries.
The computational domain spans $\left[-1/2,\,1/2\right]\times\left[-1/2,\,1/2\right]$
and is discretized on a uniform $8192\times8192$ grid for the main
parameter scan. Our own resolution tests, extended here from $128^2$ to
$8192^2$, are described below and in Figure~\ref{fig:efficiency-resolution}.
We use the same high resolution across the parameter scan to avoid mixing
physical dissipation trends with resolution effects. Two $512^2$ controls
provide a direct morphology comparison: one uses the baseline
$\mathrm{Rm}=\mathrm{Re}=10^6$, while the other uses stronger explicit dissipation,
$\mathrm{Rm}=\mathrm{Re}=10^4/3$.
We use the piecewise
parabolic method (PPM) for spatial reconstruction, combined with the
HLLD numerical flux, and a third-order Runge--Kutta method for time-stepping.

Three groups of simulations were performed by varying the resistivity
$\eta$ and viscosity $\nu$ among runs, as summarized in Table~\ref{tab:run-parameters}.
We use the sound speed and scale height
as characteristic units, $U=c_s=1$ and $L=H=1$, so that
$\mathrm{Rm}=1/\eta$, $\mathrm{Re}=1/\nu$, and $\mathrm{Pm}=\nu/\eta=\mathrm{Rm}/\mathrm{Re}$.
All other parameters are identical across the full simulation suite:
The Keplerian orbital flow is defined by the shear parameter $q_{{\rm shear}}=3/2$
and orbital frequency $\Omega_{0}=1$. The background plasma has uniform
density and pressure $\rho_{0}=1$ and $p_{0}=1$, with a $1\%$ random
density perturbation. A plasma beta $\beta_{0}=4000$ is used to determine
the reference magnetic field strength $B_{0}=\sqrt{2p_{0}/\beta_{0}}$.
The initial zero-net-flux vertical magnetic field is prescribed as
a single sine mode, $B_{y}\left(x\right)=B_{0}\sin\left(2\pi x\right)$.

\begin{table*}
\begin{tabular}{|ccc|ccc|ccc|}
\hline 
\multicolumn{3}{|c|}{Fixed $\mathrm{Pm}=1$} & \multicolumn{3}{c|}{Fixed $\mathrm{Re}=10^6$} & \multicolumn{3}{c|}{Fixed $\mathrm{Rm}=10^6$}\tabularnewline
Run & $\mathrm{Rm}$ & $\mathrm{Re}$ & Run & $\mathrm{Rm}$ & $\mathrm{Re}$ & Run & $\mathrm{Rm}$ & $\mathrm{Re}$\tabularnewline
\hline 
1 & $10^6$ & $10^6$ & 1 & $10^6$ & $10^6$ & 1 & $10^6$ & $10^6$\tabularnewline
2 & $\sqrt{10}\times10^5$ & $\sqrt{10}\times10^5$ & 8 & $\sqrt{10}\times10^5$ & $10^6$ & 5 & $10^6$ & $\sqrt{10}\times10^5$\tabularnewline
3 & $10^5$ & $10^5$ & 9 & $10^5$ & $10^6$ & 6 & $10^6$ & $10^5$\tabularnewline
4 & $\sqrt{10}\times10^4$ & $\sqrt{10}\times10^4$ & 10 & $\sqrt{10}\times10^4$ & $10^6$ & 7 & $10^6$ & $\sqrt{10}\times10^4$\tabularnewline
\hline 
\end{tabular}

\caption{Parameters for the high-resolution $8192\times8192$ runs.
The baseline (Run 1, $\mathrm{Rm}=\mathrm{Re}=10^6$) is included in each
parameter comparison. Its history covers about 30 orbits; the other
high-resolution histories cover about 10 orbits. Two $512\times512$
controls use the baseline dissipation ($\mathrm{Rm}=\mathrm{Re}=10^6$)
and stronger dissipation ($\mathrm{Rm}=\mathrm{Re}=10^4/3$).
The latter is chosen to be resolved at this grid scale. Both have
$\mathrm{Pm}=1$.}\label{tab:run-parameters}
\end{table*}

For the resolution comparisons, we vary the number of cells per side,
$N$, while holding the dissipation parameters fixed. The baseline
$\mathrm{Rm}=\mathrm{Re}=10^6$ comparison uses $N=128$, 256, 512, 1024,
2048, 4096, and 8192. To test higher resistivity, we repeat the comparison
at $\mathrm{Rm}=10^5$ and $\sqrt{10}\times10^4$, keeping
$\mathrm{Re}=10^6$. To test higher viscosity, we use
$\mathrm{Re}=\sqrt{10}\times10^4$ at fixed $\mathrm{Rm}=10^6$.

\section{Results}\label{sec:results}

\begin{figure*}
\begin{centering}
\noindent\makebox[\textwidth][l]{$J_z$ (all panels)}\par
\includegraphics[width=1\textwidth]{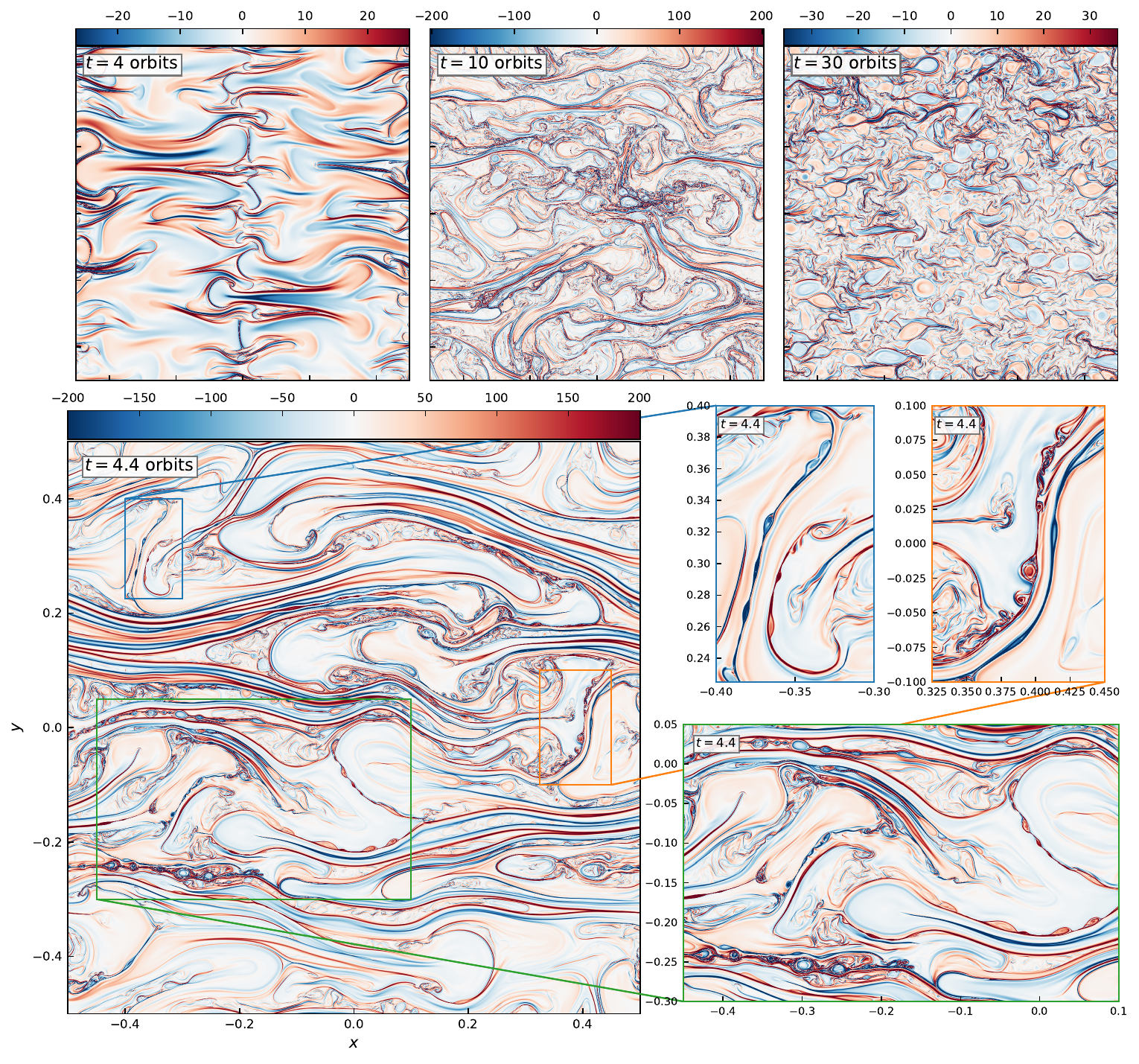}
\par\end{centering}
\caption{Snapshots of the out-of-plane (i.e., azimuthal) current densities
from the baseline Run 1 ($\mathrm{Rm}=\mathrm{Re}=10^6$, $\mathrm{Pm}=1$). The top row shows
the evolution from the onset of current-sheet disruption at $t=4$ orbits
to the subsequent nonlinear states at $t=10$ and $30$ orbits. The bottom
panels enlarge the $t=4.4$ orbit snapshot and zoom in on subdomains
where thin current sheets, plasmoids, and vortical structures are visible.
These views show how the initially macroscopic channels and sheets
fragment into smaller-scale, highly dynamic structures.}\label{fig:jz2d-vs-time}

\end{figure*}

We first examine the overall evolution from the linear to the nonlinear stage in the lowest-dissipation baseline Run 1. Snapshots of the out-of-plane (azimuthal) current
density $J_{z}$ are shown in Figure~\ref{fig:jz2d-vs-time}. At
early times, smooth MRI channel flows form as the primary MRI modes
grow. As the counter-streaming radial channel flows intertwine,
the embedded current sheets form and elongate to large aspect ratios
that favor secondary disruption.
The initial maxima of the integrated current density, stresses, and
heating mark the first strongly nonlinear disruption, although these
maxima need not occur at exactly the same time. The initially smooth
channels fragment between $t=4$ and about $4.6$ orbits, producing
abundant plasmoid chains and strong vortices. In this baseline
run, the high spatial resolution resolves the dynamics at low explicit
resistivity and viscosity, with repeated channel formation and disruption
persisting throughout the simulation. At later times, for example at $t=30$
orbits, the large-scale flow channels associated with the initial
conditions are replaced by smaller-scale but pervasive structures.
Overall, the baseline run exhibits a nonlinear regime with more abundant fine-scale
structure and stronger intermittency than lower-Reynolds-number or more
numerically dissipative MRI calculations. A detailed field-and-flow view of the first major disruption
is deferred to Figure~\ref{fig:2d-zoomed-in-fieldlines-flows} in the Appendix.

\begin{figure*}
\begin{centering}
\noindent\begin{minipage}[c]{1\textwidth}%
\begin{center}
\includegraphics[width=1\textwidth]{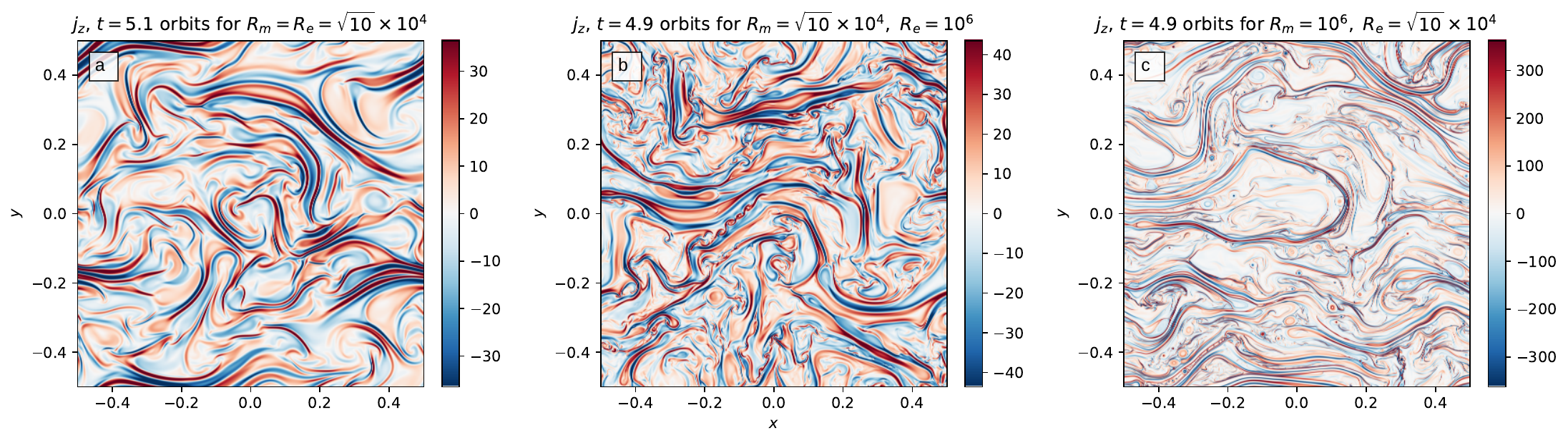}
\par\end{center}%
\end{minipage}
\par\end{centering}
\begin{centering}
\noindent\begin{minipage}[c]{1\textwidth}%
\begin{center}
\includegraphics[width=1\textwidth]{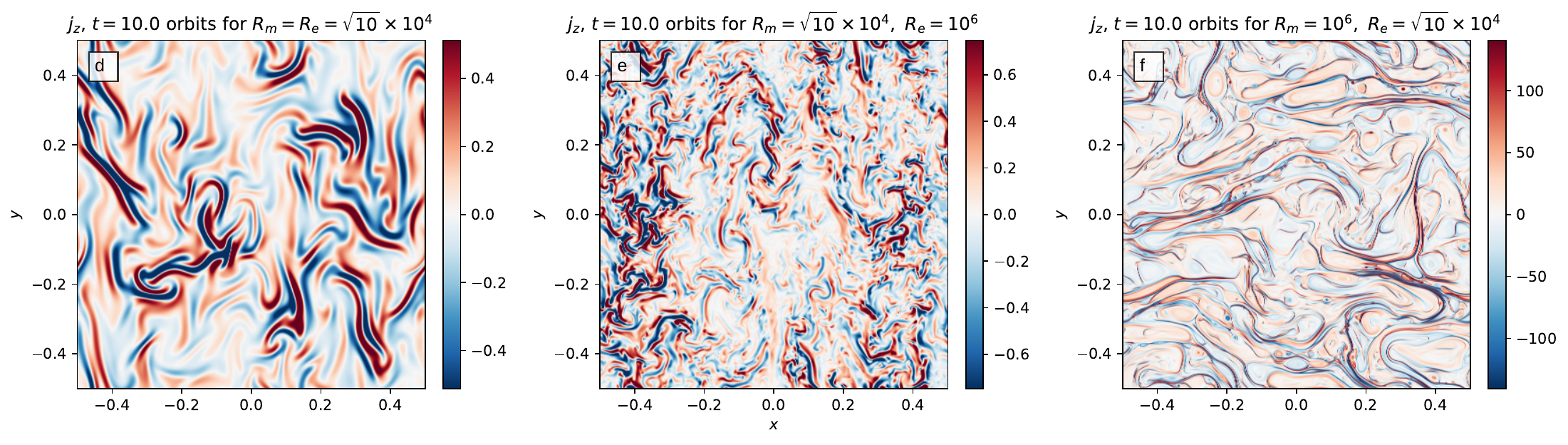}
\par\end{center}%
\end{minipage}
\par\end{centering}
\caption{Out-of-plane current density across selected runs evaluated at the
initial disruption, near the peak integrated $J_{z}^{2}$ (top row), and at
$t=10$ orbits (bottom row) in each run. They may be compared against
the panels of $t=4.4$ or $10$ orbits in Figure~\ref{fig:jz2d-vs-time}
for the baseline run with $\mathrm{Rm}=\mathrm{Re}=10^6$ and $\mathrm{Pm}=1$. The left column shows
the most dissipative fixed-$\mathrm{Pm}$ run, with $\mathrm{Rm}=\mathrm{Re}=\sqrt{10}\times10^4$
and $\mathrm{Pm}=1$. The middle column shows the fixed-$\mathrm{Re}=10^6$ run with
$\mathrm{Rm}=\sqrt{10}\times10^4$ and $\mathrm{Pm}=10^{-3/2}$. The right column shows
the fixed-$\mathrm{Rm}=10^6$ run with $\mathrm{Re}=\sqrt{10}\times10^4$ and
$\mathrm{Pm}=10^{3/2}$.}\label{fig:2d-compare-runs}
\end{figure*}

Having established the violent, intermittent plasmoid formation and
vortex disruption in the baseline run, we now use representative cases
to give a direct visual comparison of how the morphology changes as
Ohmic and viscous dissipation are varied. Each column of Figure~\ref{fig:2d-compare-runs}
shows the most dissipative run from one comparison group as summarized
in Table~\ref{tab:run-parameters}. The top-row snapshots are taken
near the first strong peak of the volume-integrated $J_{z}^{2}$
in each run and can be compared with the $t=4.4$ orbit panel of Figure~\ref{fig:jz2d-vs-time}
for the baseline run. In Figure~\ref{fig:2d-compare-runs}(a), where
$\mathrm{Pm}=1$ is maintained while $\mathrm{Rm}=\mathrm{Re}$ decreases to $\sqrt{10}\times10^4$,
the system is much smoother, with little fine-scale structure and
minimal evidence of plasmoids. In Figure~\ref{fig:2d-compare-runs}(b),
where $\mathrm{Re}=10^6$ is fixed and $\mathrm{Rm}$ decreases to $\sqrt{10}\times10^4$,
plasmoid-like structures are also strongly suppressed, while some
large-scale vortices remain visible. By contrast, in
Figure~\ref{fig:2d-compare-runs}(c),
where $\mathrm{Rm}=10^6$ is fixed and $\mathrm{Re}$ decreases to $\sqrt{10}\times10^4$,
much of the fine-scale current-sheet hierarchy observed in the baseline run persists,
and the plasmoid signatures remain distinct. Figure~\ref{fig:2d-compare-runs}(d-f)
shows the same comparison at $t=10$ orbits. The contrast becomes
even clearer there: increasing $\eta$ rapidly dissipates
the fine structure, whereas increasing $\nu$ at fixed low $\eta$
still leaves widespread thin current sheets. These visual comparisons
show that dissipation reorganizes the nonlinear morphology primarily
through resistive, not viscous, smoothing.

\begin{figure*}
\begin{centering}
\includegraphics[width=0.9\textwidth]{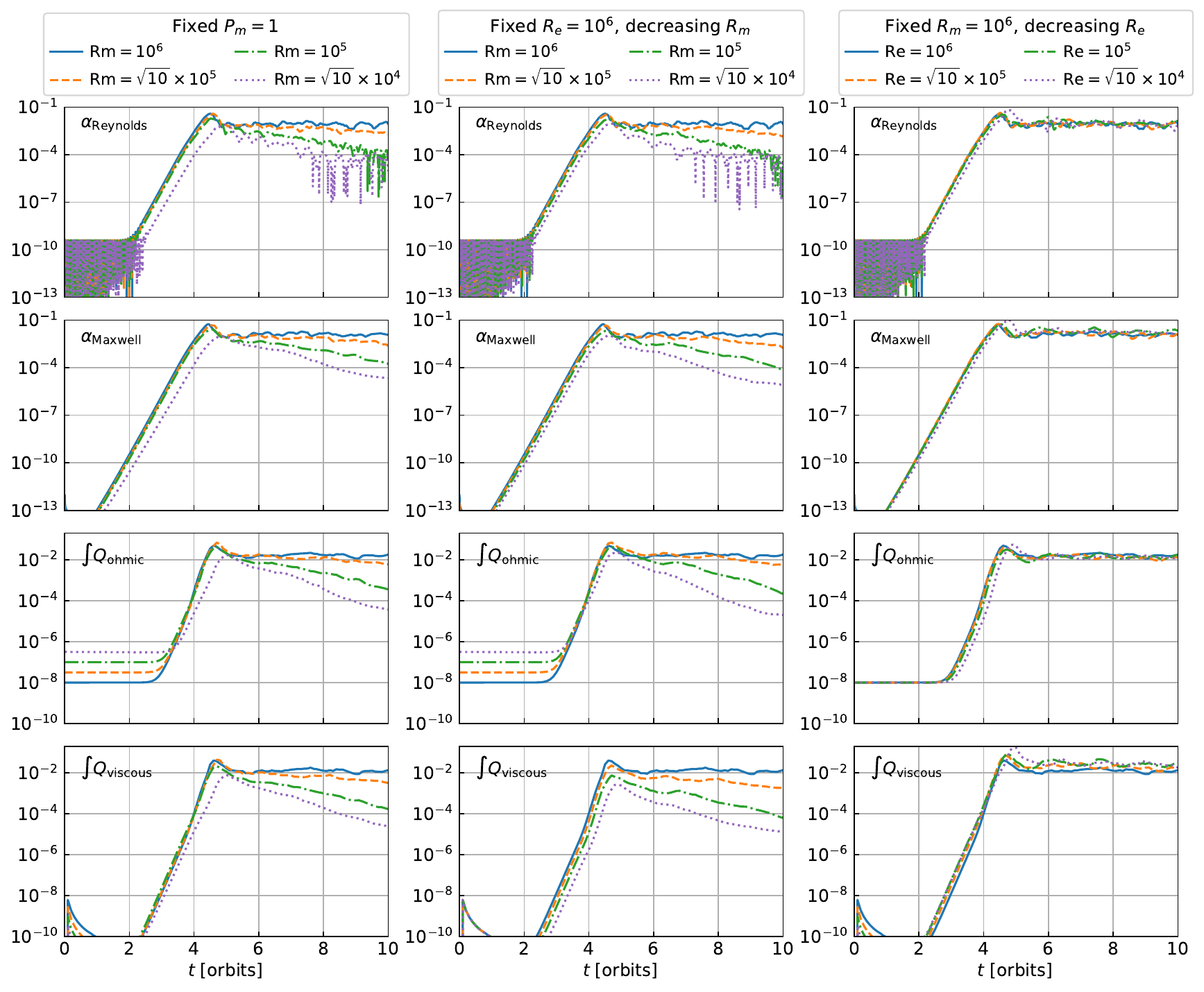}
\par\end{centering}
\caption{Time evolution of angular momentum transport and heating diagnostics
from selected runs. From top to bottom, the rows show the Reynolds stress,
Maxwell stress, integrated Ohmic heating rate, and integrated viscous
heating rate. The local heating densities are defined as
$Q_{\eta}=\eta|\mathbf{J}|^{2}$ and $Q_{\nu}=\tau_{ij}\partial_j v_i$, with
$\tau_{ij}=2\rho\nu\left(S_{ij}-\delta_{ij}\nabla\cdot\mathbf{v}/3\right)$
and $S_{ij}=(\partial_j v_i+\partial_i v_j)/2$; the plotted heating
rates are domain integrals of these quantities.
The stress magnitudes are shown on logarithmic axes.
The three columns show the fixed-$\mathrm{Pm}=1$ sequence, the fixed-$\mathrm{Re}=10^6$
sequence with decreasing $\mathrm{Rm}$, and the fixed-$\mathrm{Rm}=10^6$ sequence with
decreasing $\mathrm{Re}$, respectively. Blue, orange, green, and purple
denote increasing dissipation within each sequence; line styles provide
an additional distinction. The parameter spectra in
Figure~\ref{fig:energy-spectra} and the kurtosis curves in
Figure~\ref{fig:kurtosis-history} use the same convention.}
\label{fig:alpha-vs-time}
\end{figure*}

The next question is whether these morphology differences are mirrored
in the domain-integrated transport and heating diagnostics. The first
two rows of Figure~\ref{fig:alpha-vs-time} show the time evolution
of the domain-integrated Reynolds and Maxwell stresses for different
run groups (columns), defined by
$\alpha_{\rm R}=\langle\rho u_xu_z\rangle$ and
$\alpha_{\rm M}=-\langle B_xB_z\rangle$.
Here $\mathbf{u}=\mathbf{v}-\mathbf{v}_K$ is the velocity relative to the
background shear, and angle brackets denote a domain average. 
Despite the striking morphology differences, the initial Maxwell and
Reynolds stress peaks remain of broadly similar magnitude across the
three parameter sequences. Differences become more pronounced during
the subsequent decay, as resistive and viscous dissipation reduce the
energy available for transport and the stresses weaken from their initial
peaks.
In the first column, increasing $\eta$ and $\nu$ together leads to a faster
decline, with later stresses differing by more than an order of magnitude.
The middle column, at fixed $\mathrm{Re}=10^6$, shows a similar dependence
on resistivity. By comparison, increasing viscosity at fixed
$\mathrm{Rm}=10^6$ in the right column produces much weaker changes.

An analogous separation between transport and small-scale magnetic
structure was found in 3D zero-net-flux simulations at fixed
$\mathrm{Pm}=4$: as $\mathrm{Re}$ and $\mathrm{Rm}$ increased together, the
mean stress changed little while magnetic energy shifted toward smaller
scales over the same sequence \citep{fromangMHDSimulationsMagnetorotational2010}.
However, their highest Reynolds values, $\mathrm{Re}=1.25\times10^4$ and
$\mathrm{Rm}=5\times10^4$, were below those reached here.

The lower two rows of Figure~\ref{fig:alpha-vs-time} add the corresponding
Ohmic and viscous heating histories. We compute the local Ohmic heating
density as $Q_{\eta}=\eta|\mathbf{J}|^{2}$ and the local viscous heating
density as $Q_{\nu}=\tau_{ij}\partial_j v_i$, with
$\tau_{ij}=2\rho\nu\left(S_{ij}-\delta_{ij}\nabla\cdot\mathbf{v}/3\right)$
and $S_{ij}=(\partial_j v_i+\partial_i v_j)/2$. The velocity gradients are
taken from the full velocity field, including the background shear. The
plotted heating rates are the corresponding domain integrals,
$\dot{E}_{\eta}=\int Q_{\eta}\,dA$ and
$\dot{E}_{\nu}=\int Q_{\nu}\,dA$. At
early times, the heating rates mainly reflect the explicit coefficients:
Ohmic heating is larger in the more resistive cases, while viscous heating
is larger in the more viscous cases. During channel disruption and
later nonlinear stages, the heating rates show group-level trends across
the run sequences that resemble those of the Reynolds and Maxwell
stresses in the upper rows. In
particular, the late-time heating rates also depend on resistivity.
In the last column, with fixed $\mathrm{Rm}$, their variation with
$\mathrm{Re}$ is weaker. The weak
dependence of the viscous heating on $\mathrm{Re}$ differs from the simple
coefficient-scaling expectation $Q_{\nu}\propto\nu$.

\begin{figure*}
\begin{centering}
\includegraphics[width=1\textwidth]{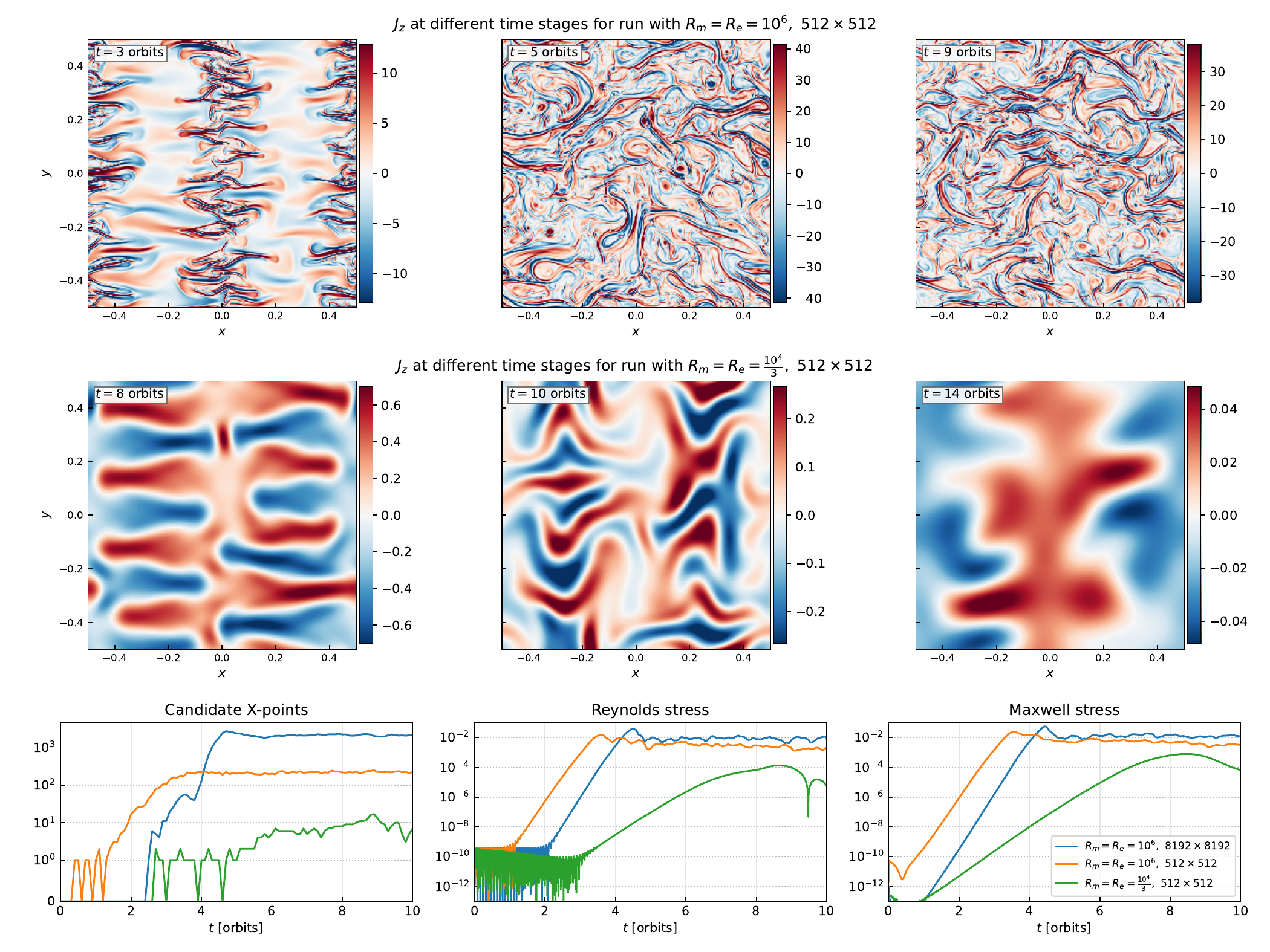}
\par\end{centering}
\caption{Resolution-control comparison at fixed $\mathrm{Pm}=1$. The first
row shows $J_{z}$ snapshots from the $512\times512$ run with the
same nominal Reynolds numbers as the $8192\times8192$ baseline
($\mathrm{Rm}=\mathrm{Re}=10^6$), which is under-resolved at this grid scale. The
second row shows the $512\times512$ control with stronger
explicit dissipation ($\mathrm{Rm}=\mathrm{Re}=10^4/3$), chosen to be resolved at
low resolution. The bottom row compares the X-point count, Reynolds
stress, and Maxwell stress against the $8192\times8192$ baseline run.
The X-point count is used here as a proxy for reconnection activity
and plasmoid formation, not as an exact count of fully developed
plasmoids.}\label{fig:lowres-resolution-comparison}
\end{figure*}

The preceding comparisons vary the explicit dissipation parameters
within the high-resolution suite. As a separate resolution-control
test, we also compare the high-resolution baseline with two $512\times512$
runs at fixed $\mathrm{Pm}=1$: one using the same nominal Reynolds numbers
as the baseline but under-resolved at this grid scale, and one using
stronger explicit dissipation chosen to be resolved at low resolution.
Figure~\ref{fig:lowres-resolution-comparison} shows that the under-resolved
high-Reynolds-number run still develops active current sheets and
reconnecting structures, but lacks the rapid, continuous plasmoid
production visible in the high-resolution baseline. Over the first ten orbits shown, its Maxwell and
Reynolds stresses are lower than the baseline but remain comparable
at the order-of-magnitude level. The lower-Reynolds-number resolved
run is more diffusive and has much weaker stresses. The X-point count,
motivated by magnetic critical-point diagnostics used in 2D MHD turbulence
\citep{Servidio2009}, is used as a topology-based proxy for reconnection
and plasmoid activity rather than as an exact plasmoid count.
The detector and its parameters are described in
Appendix~\ref{app:diagnostics}. The high-resolution baseline reaches a
substantially larger peak X-point count than either $512^2$ run, while
stronger explicit dissipation further suppresses the count. This comparison
therefore provides a control on what low-resolution calculations can
retain and what small-scale dynamics they miss.

The extended baseline sequence quantifies the peak-stress comparison.
Taking the maximum of each signed stress over $0.5\leq t\leq8$ orbits,
we find $\alpha_{\rm M}^{\rm peak}=0.0087$--$0.0566$ and
$\alpha_{\rm R}^{\rm peak}=0.0058$--$0.0390$ across $128^2$--$8192^2$.
Both ranges span less than one decade. These peaks therefore retain useful
order-of-magnitude consistency even where the fine morphology is poorly
resolved. Across the reported resolutions, the non-unit-$\mathrm{Pm}$
sequences at fixed $\mathrm{Re}=10^6$ show peak variations of a few,
while the larger-viscosity sequence spans about one decade.
For a fixed physical duration and comparable characteristic speeds, the
number of cells scales as $N^2$ and a CFL-limited timestep scales as
$N^{-1}$, giving computational work proportional to $N^3$.
Note that, in the baseline sequence, the initial peak stresses vary by
less than a factor of seven across a resolution range corresponding to
an estimated $2.6\times10^5$-fold increase in computational work.

After the initial peaks, the stresses decay and become more sensitive
to resolution, eventually falling far below their peak values. Physical
dissipation also changes the magnetic and kinetic energies available for
transport. Changing resistivity therefore affects the magnetic-energy
reservoir as well as the stress.

\begin{figure*}
\begin{centering}
\includegraphics[width=1\textwidth]{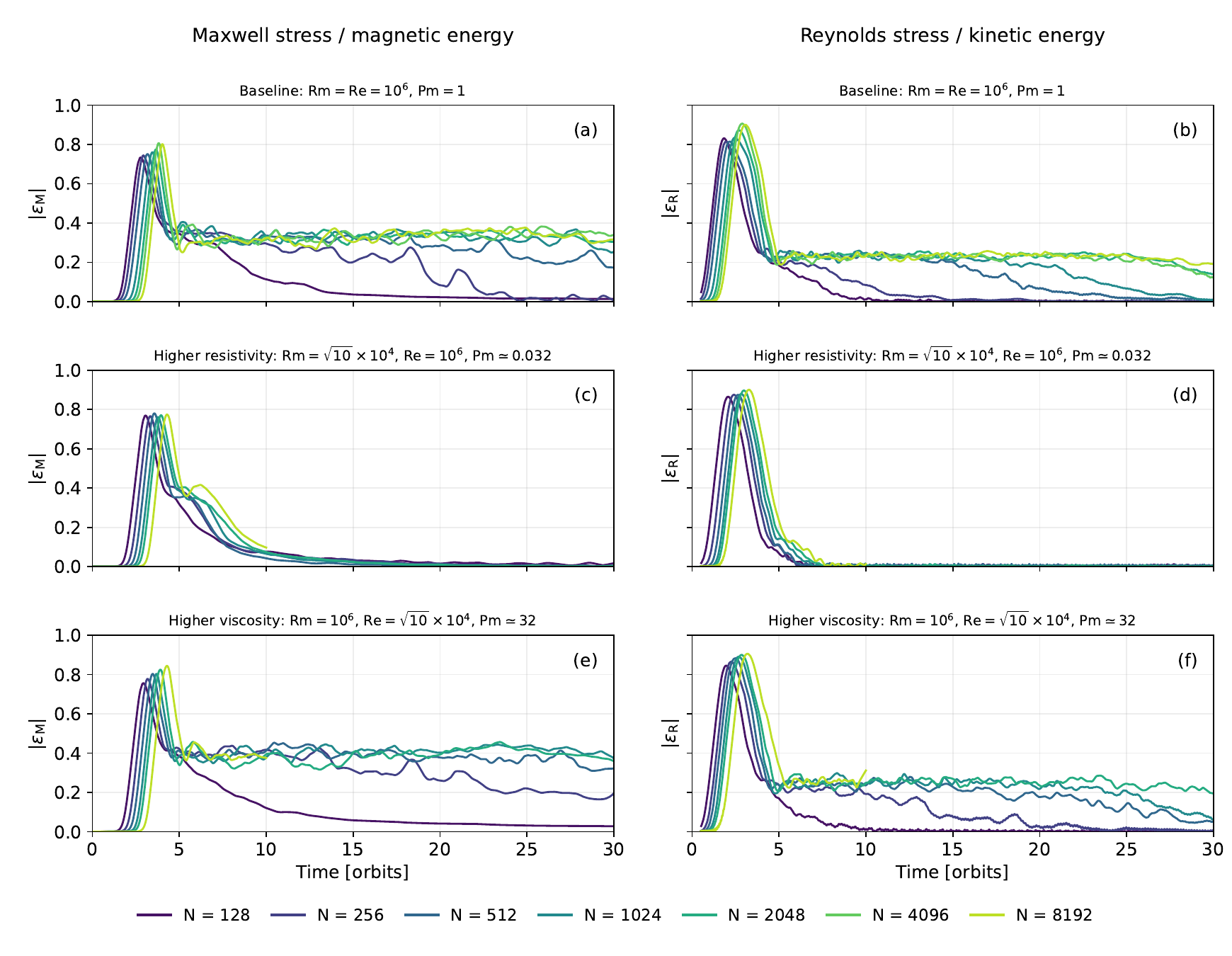}
\par\end{centering}
\caption{Resolution comparisons of the normalized transport stresses defined in
Equation~\ref{eq:efficiencies}. The left and right columns show the
magnitudes of the one-orbit running means of the normalized Maxwell and Reynolds
stresses, respectively, on linear axes.
(a,b) Baseline: $\mathrm{Rm}=\mathrm{Re}=10^6$.
(c,d) Higher resistivity: $\mathrm{Rm}=\sqrt{10}\times10^4$ at fixed
$\mathrm{Re}=10^6$.
(e,f) Higher viscosity: $\mathrm{Re}=\sqrt{10}\times10^4$ at fixed
$\mathrm{Rm}=10^6$.
The same color denotes the same resolution in every panel and in
Figure~\ref{fig:energy-spectra}(b). Curves end
at the last available sample or at 30 orbits; an endpoint need not mark
the end of a plateau. In particular, the $8192^2$ histories cover about
30 orbits in the baseline case and 10 orbits in the other two cases.}\label{fig:efficiency-resolution}
\end{figure*}

To compare transport more fairly in this two-dimensional system without
a sustained dynamo, we normalize the Maxwell and Reynolds stresses by the
magnetic and fluctuation kinetic energies, respectively. We define the
normalized transport stresses as
\begin{eqnarray}
\epsilon_{\rm M}&=&\frac{\alpha_{\rm M}}{E_B},\qquad
\epsilon_{\rm R}=\frac{\alpha_{\rm R}}{E_K},\nonumber\\
E_B&=&\left\langle\frac{B^2}{2}\right\rangle,\qquad
E_K=\left\langle\frac{\rho u^2}{2}\right\rangle.
\label{eq:efficiencies}
\end{eqnarray}
This normalization separates changes in field or flow amplitude from
changes in the transport produced per unit energy. The magnetic energy
includes all three components and the initial field; the kinetic energy
excludes the background shear. Figure~\ref{fig:efficiency-resolution}
shows approximately constant normalized stresses during intervals in which the
energies and stresses decay. We use the term plateau to describe these
approximately flat stages; the averaging procedure is given in
Appendix~\ref{app:diagnostics}.

Figure~\ref{fig:efficiency-resolution} shows that the plateau level and
its persistence have different resolution dependences. After the initial
peak, several baseline runs in panels (a,b) have normalized Maxwell and Reynolds
stresses near 0.3 and 0.2, respectively, even as their energies and
stresses decay. Coarser runs leave these stages earlier, particularly
for the normalized Reynolds stress.

Increasing resistivity in panels (c,d) shortens the approximately constant stage in
both diagnostics, followed by a decline in normalized stress. The higher-viscosity
comparison in panels (e,f) retains
a broadly similar pattern to the baseline, with normalized Maxwell stresses of
order 0.3--0.4 and normalized Reynolds stresses of order 0.2 during its flat stages.
These comparisons support an empirical stage of approximately constant
stress per unit energy, whose persistence depends on resolution and
physical dissipation.

\begin{figure*}
\begin{centering}
\includegraphics[width=1\textwidth]{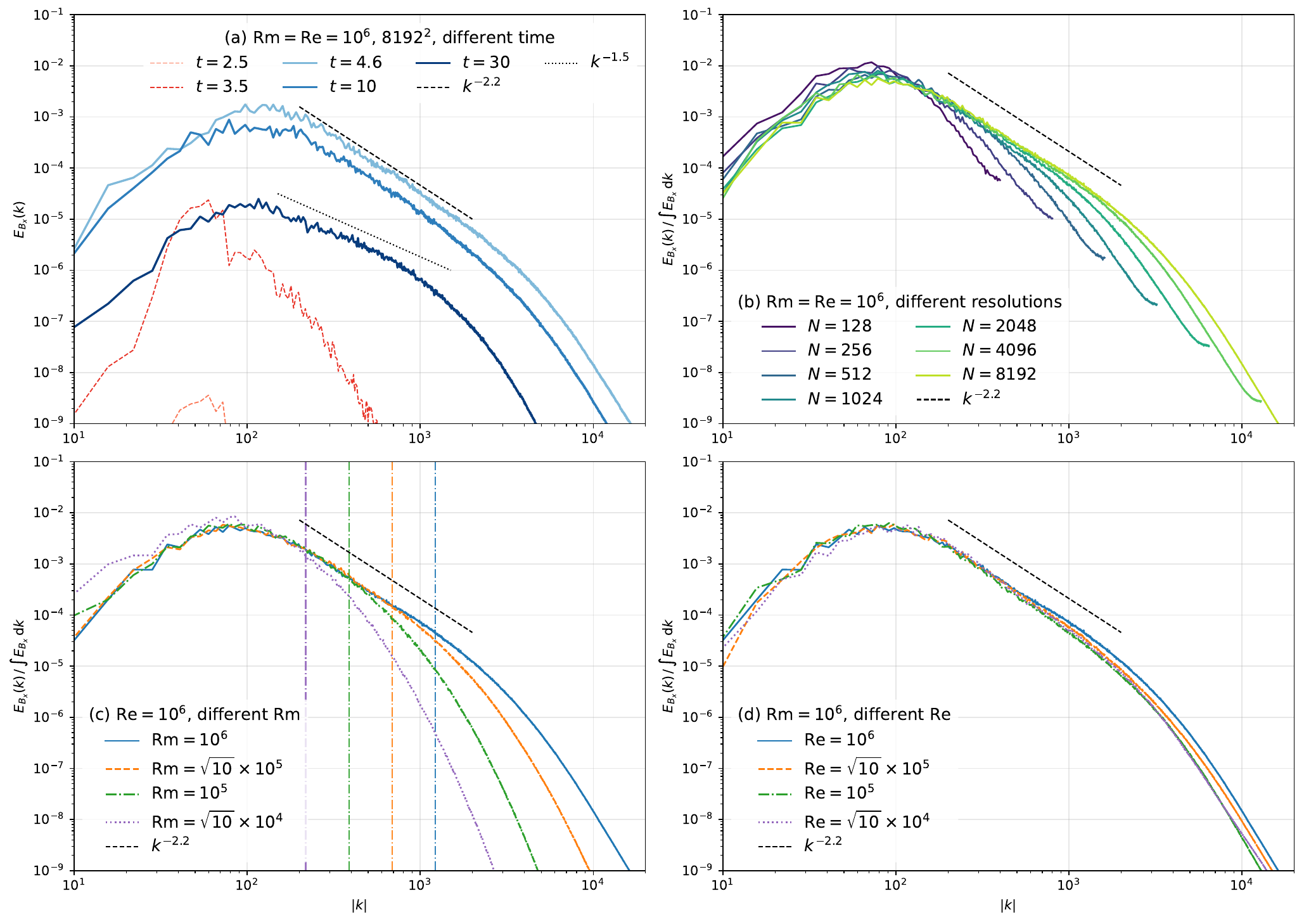}
\par\end{centering}
\caption{Magnetic spectra $E_{B_x}(k)$ of the radial field component, binned in
$|k|$ with $\Delta k=2\pi$ in a box of unit size. (a) Baseline Run 1
($\mathrm{Rm}=\mathrm{Re}=10^6$, $8192^2$) at five times spanning the channel
disruption; the spectra are shown as raw power and the dashed and dotted lines mark
$k^{-2.2}$ and $k^{-1.5}$. (b) $N=128^2$--$8192^2$
at $\mathrm{Rm}=\mathrm{Re}=10^6$, including $4096^2$.
(c) Fixed $\mathrm{Re}=10^6$ with different $\mathrm{Rm}$; the vertical lines
mark $k_\eta=(q_{\rm shear}\Omega_0/\eta)^{1/2}$, with
$k_\eta\simeq1225$, $689$, $387$, and $218$ for the blue, orange,
green, and purple curves, respectively.
(d) Fixed $\mathrm{Rm}=10^6$ with different $\mathrm{Re}$. In (b)--(d) each spectrum is
normalised by its integral over the full resolved range and averaged over
$t-t_{\rm sat}=0.5\pm0.2$ orbits; the $k^{-2.2}$ reference is drawn in all panels
and $k^{-1.5}$ in (a) only. Colors and line styles in (c,d) match the
corresponding parameter scans in Figure~\ref{fig:alpha-vs-time}.
Panel (b) uses the viridis color map to indicate resolution.}\label{fig:energy-spectra}
\end{figure*}

We next examine the magnetic energy spectra to compare how power is
distributed across spatial scales. Figure~\ref{fig:energy-spectra}(a)
shows the radial-field spectrum $E_{B_x}(k)$ of the high-resolution baseline
run before channel disruption ($t=2.5$ and $3.5$ orbits), during disruption
($t=4.6$ orbits), and during the later evolution ($t=10$ and $30$ orbits).
Before disruption, the spectrum has a single dominant maximum and falls
steeply toward larger $k$, without the extended range seen at later times.
During disruption, the spectrum develops a range close to $k^{-2.2}$,
as reported in studies of plasmoid-mediated MHD turbulence
\mbox{\citep{dongRolePlasmoidInstability2018a,dongReconnectiondrivenEnergyCascade2022}}.
At later times it softens toward $k^{-1.5}$.

Panels (b)--(d) then compare resolution and dissipation at a common
stage after disruption. To compare spectral shapes, each spectrum is
divided by its own integral before averaging over
$t-t_{\rm sat}=0.5\pm0.2$ orbits. The smoothed disruption marker
$t_{\rm sat}$ is defined in Appendix~\ref{app:diagnostics}.

At fixed $\mathrm{Rm}=\mathrm{Re}=10^6$, panel (b) shows increasing
small-scale magnetic power as the grid is refined. Thus the spectra remain
sensitive to resolution even where the plateaus in normalized stress
have broadly similar levels.

The next two panels separate the effects of resistivity and viscosity.
In panel (c), at fixed $\mathrm{Re}=10^6$, the high-$k$ spectra fall more
rapidly as resistivity increases. The marked wavenumbers
$k_\eta=(q_{\rm shear}\Omega_0/\eta)^{1/2}$ estimate where resistive
diffusion, with rate $\eta k^2$, balances the background shear, providing
a physical reference for the shift in spectral power.

By comparison, varying viscosity at fixed $\mathrm{Rm}=10^6$ in
panel (d) produces much smaller changes in the magnetic spectra below
$k\approx200$, over the parameter range sampled here.

\section{Discussion}\label{sec:discussion}

Our simulations show that current-sheet morphology, peak stresses, and
normalized transport stresses place different demands on resolution. The initial
peak stresses remain within approximately one order of magnitude across
the baseline resolution sequence, despite large changes in plasmoid
production and current-sheet structure. During subsequent decay, the weaker or
residual stresses become substantially more dependent on resolution. A separate
regularity is an approximately constant stress per unit magnetic or
kinetic energy during parts of the nonlinear evolution. Where these
plateaus persist, their levels are broadly similar, while their durations
remain sensitive to resolution and dissipation.

Stress comparisons across different resistivities also include the
physical effect of dissipation on the available magnetic energy. In this
axisymmetric zero-net-flux system, the field is not maintained by a
sustained dynamo, although shear continues to supply energy during the
transient evolution. A reduction in late-time Maxwell stress can therefore
coexist with a much smaller change in stress per unit magnetic energy
during a plateau. Stronger resistivity also shortens the plateaus in both
the normalized Maxwell and Reynolds stresses (Figure~\ref{fig:efficiency-resolution}).
Its influence is therefore evident in the duration of approximately
constant stress per unit energy as well as in the declining stress
amplitudes.

The parasitic-instability framework relates channel geometry to
normalized stress. \citet{Pessah2009,Pessah2010} estimate termination when
the fastest parasite grows as rapidly as the primary MRI channel.
The termination amplitude also depends on which primary and parasitic
modes fit within the domain and whether non-axisymmetric parasites are
allowed \citep{Pessah2009}.
At low viscosity, \citet{Pessah2010} finds a nearly dissipation-independent
termination stress in the weakly resistive regime and a smaller stress
in the resistive regime. Our Figure~\ref{fig:alpha-vs-time} shows broadly
similar initial stress peaks and a stronger resistivity dependence during
subsequent decay in a zero-net-flux field.
In the weakly dissipative regime, Pessah's analysis allowing
non-axisymmetric KH parasites gives an approximately constant
$\alpha_{\rm sat}\beta_{\rm sat}\simeq0.4$ for primary channels in a
uniform vertical field. Our normalized transport stresses use the total domain energies during the subsequent nonlinear evolution
of a zero-net-flux system. The different normalization and evolutionary
stage call for a separate interpretation of these plateaus, although
their approximately constant stress per unit energy may be related to
Pessah's $\alpha_{\rm sat}\beta_{\rm sat}$ diagnostic.

\citet{Obergaulinger2009} found resistive disruption of MRI channels in
axisymmetric semi-global simulations, connecting their termination
mechanism to the tearing-mediated disruption examined here.
\citet{Rembiasz2016b} show that permitting non-axisymmetric KH parasites
in three dimensions can terminate the channels earlier and at lower
magnetic stress than in axisymmetry. \citet{Rembiasz2016a} further show
that amplification at termination depends on how the parasites are
seeded and on the termination criterion. These studies establish how
the accessible parasites affect channel termination; our simulations
follow the subsequent plasmoid-rich evolution and measured normalized
transport stresses.

During active plasmoid formation, the magnetic spectrum approaches
$k^{-2.2}$, as in studies of reconnection-mediated MHD turbulence
\citep{Loureiro2017,boldyrevMagnetohydrodynamicTurbulenceMediated2017,
Mallet2017,Comisso2018,dongRolePlasmoidInstability2018a,
dongReconnectiondrivenEnergyCascade2022}. It later softens toward
$k^{-1.5}$, while the later kinetic spectra remain closer to
$k^{-1.5}$. In this problem MRI channels produce elongated sheets
directly, providing a route to tearing disruption that can differ
from the formation of sheets by scale-dependent alignment in turbulence.

Again, in three dimensions the primary axisymmetric channels remain available,
while additional non-axisymmetric parasites can change their termination
amplitude and the subsequent flow structure. A sustained turbulent dynamo
can replenish magnetic energy and support continuing transport. The
broadly similar normalized stresses during the plateaus motivate tests of whether
dynamo replenishment can sustain substantial stress at resolutions that
leave the finest current-sheet and plasmoid structures unresolved.
The dynamo and its energy level depend on resolution, dissipation, and
domain geometry
\citep{fromangMHDSimulationsMagnetorotational2007,Fromang2007II,
shiSaturationMagnetorotationalInstability2016}. A key test is whether both
the maintained magnetic-energy level and the stress per unit energy
stabilize as resolution increases.

\begin{acknowledgments}
LW would like to thank Xiaochen Sun (Princeton University) for useful discussions on MRI physics. We would like to thank Ziyu Huang (Georgia Institute of Technology) for initial tests of the simulation input deck. This work was supported by DOE grant DE-SC0024639, NSF grants AGS-2438328, AGS-2301338, PHY-2512037, NASA grant 80NSSC25K0050, the Alfred P. Sloan Research Fellowship, and the IBM Einstein Fellow Fund at the Institute for Advanced Study, Princeton. This research used GPU resources of the National Energy Research Scientific Computing Center (NERSC), a Department of Energy User Facility (project m4453-2025). We would also like to acknowledge computing support from the NASA High-End Computing (HEC) Program through the NASA Advanced Supercomputing (NAS) Division at Ames Research Center, and the Derecho system (\url{doi:10.5065/qx9a-pg09}) provided by the NSF National Center for Atmospheric Research (NCAR), sponsored by the National Science Foundation. The open-source code AthenaK is publicly available at \url{https://github.com/IAS-Astrophysics/athenak}.
\end{acknowledgments}

\appendix

\section{Zoomed-In Demonstration of Channel Disruption}

\begin{figure*}
\begin{centering}
\includegraphics[width=1\textwidth]{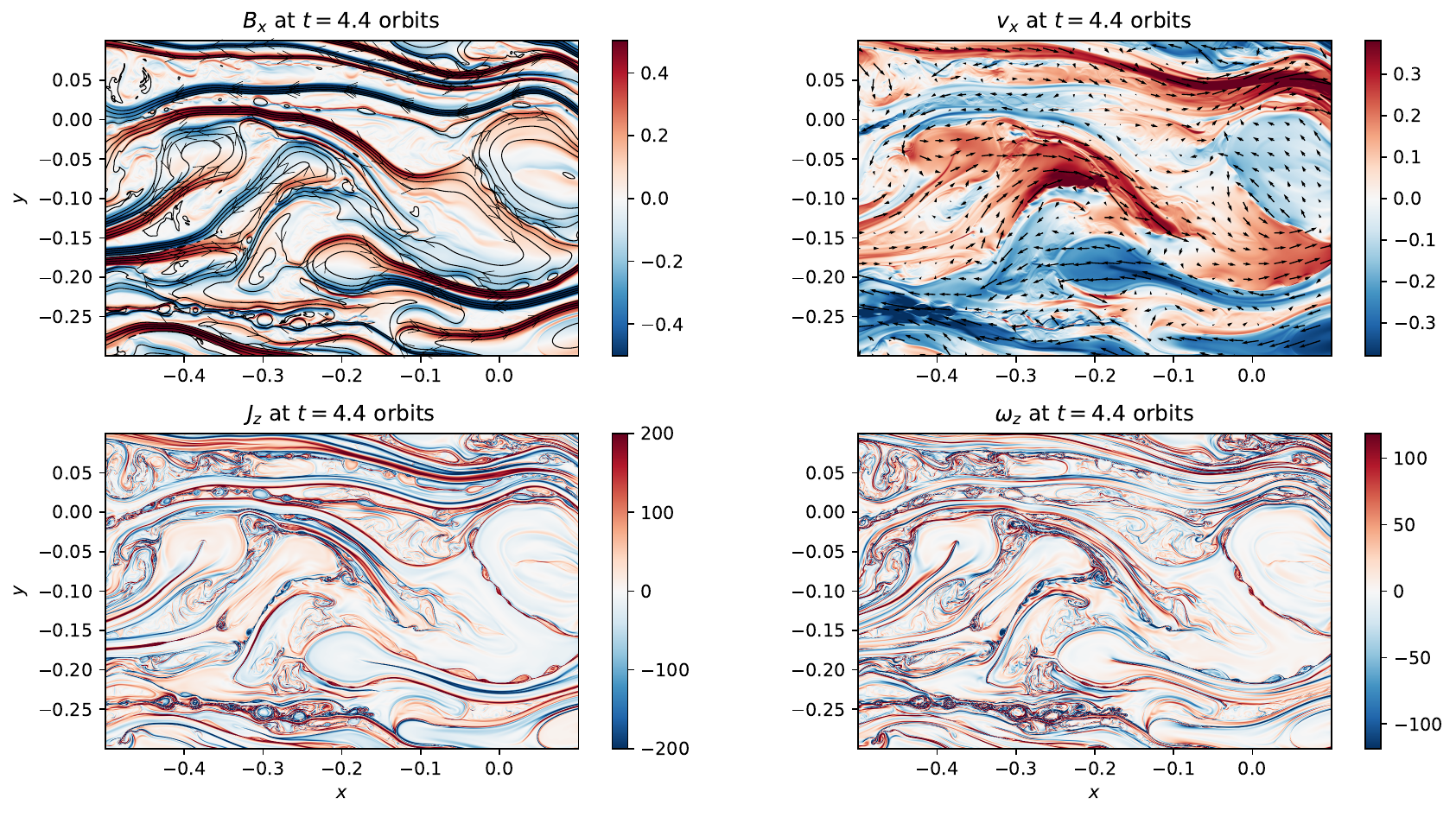}
\par\end{centering}
\caption{Zoomed-in snapshots of the radial magnetic field, flow,
out-of-plane current density, and vorticity from the baseline Run
1 ($\mathrm{Rm}=\mathrm{Re}=10^6$, $\mathrm{Pm}=1$) at $t=4.4$ orbits, during the disruption
of the MRI flows and current sheets. In-plane field lines and flow
vectors are overlaid on the top left and right panels, respectively.
At this stage, the system is still dominated by the first streak of
counter-streaming radial MRI flows, which stretch the embedded current
sheets and may give rise to plasmoids and/or vortices.}\label{fig:2d-zoomed-in-fieldlines-flows}
\end{figure*}

To illustrate the local structure of the first major disruption
in greater detail, Figure~\ref{fig:2d-zoomed-in-fieldlines-flows}
shows a zoomed-in view from the baseline run during channel disruption.
The panels display the magnetic field ($B_{x}$), flow ($v_{x}$),
out-of-plane current density ($J_{z}$), and vorticity ($\omega_{z}$).
In-plane magnetic field lines and flow vectors are overlaid in the
top panels. Chains of plasmoids form preferentially at locations
where the magnetic field reverses direction and current sheets become
highly elongated. Strong velocity shear and vortical structures
accompany several of these current sheets.

\section{Diagnostic Methods}\label{app:diagnostics}

\subsection{Normalized transport stresses and disruption markers}

Overlapping history segments from restarts are replaced by their later
continuation before averaging. We form the signed ratios in
Equation~\ref{eq:efficiencies} before applying a one-orbit running mean;
their magnitudes are displayed on linear axes. We use ``plateau'' to describe an interval in which the normalized stress
remains approximately constant as the corresponding energy and stress
decline.
The available history length limits the time over which its persistence
can be assessed.

For the spectral comparisons, $t_{\rm sat}$ marks the smoothed maximum
of $\int J_z^2\,dA$ during the initial disruption. We search over
2--10 orbits, normally using measurements every 0.2 orbit and a
five-sample running mean. Three samples are used when fewer than
15 measurements are available. For a broad or unresolved maximum,
we use the maximum Maxwell stress over 0.5--8 orbits instead; this
substitution is needed for the $2048^2$ run with
$\mathrm{Rm}=10^5$ and $\mathrm{Re}=10^6$.
This phase marker is separate from the unsmoothed peak stresses quoted
in Section~\ref{sec:results}, and from the earlier morphological onset.

\subsection{Magnetic X-points}

For a two-dimensional field, $B_x=\partial_y\psi$ and
$B_y=-\partial_x\psi$, an X-point is a saddle of the flux function
$\psi$, where the in-plane field vanishes and the Hessian determinant
is negative \citep{Servidio2009}. The counts in
Figure~\ref{fig:lowres-resolution-comparison} use a detector based on
local field reversals, adapted from \citet{Kalluri2025}.
We smooth $B_x$ and $B_y$ with a Gaussian of standard deviation one cell
and consider candidates in the lowest 10\% of in-plane field magnitude.
At each candidate, we test local field reversals along directions tangent
and normal to contours of $J_z$. The normal field component must reverse
along the tangent direction, and the tangent component along the normal
direction. A positive product of the corresponding cross-gradients
selects X-type rather than O-type geometry. We use bilinear interpolation
to sample the field at distances of one, two, and three cells on either
side of the candidate. All tests must hold at each distance, and the
larger amplitude in each tested pair must exceed $10^{-8}$ in code units.

We group candidates connected by separations of at most 0.006
in box units, retain the minimum-field member of each group, and
remove duplicates separated by less than 0.005. The plotted counts
use the native grid in all three runs. The cell-based smoothing and
sampling distances correspond to different physical lengths at different
resolutions. Consequently the counts identify changes in the abundance
of candidate X-points; interpreting their absolute values requires
accounting for this resolution dependence.

\section{Current Density and Vorticity Kurtosis}\label{app:intermittency}

\begin{figure*}
\begin{centering}
\includegraphics[width=0.88\textwidth]{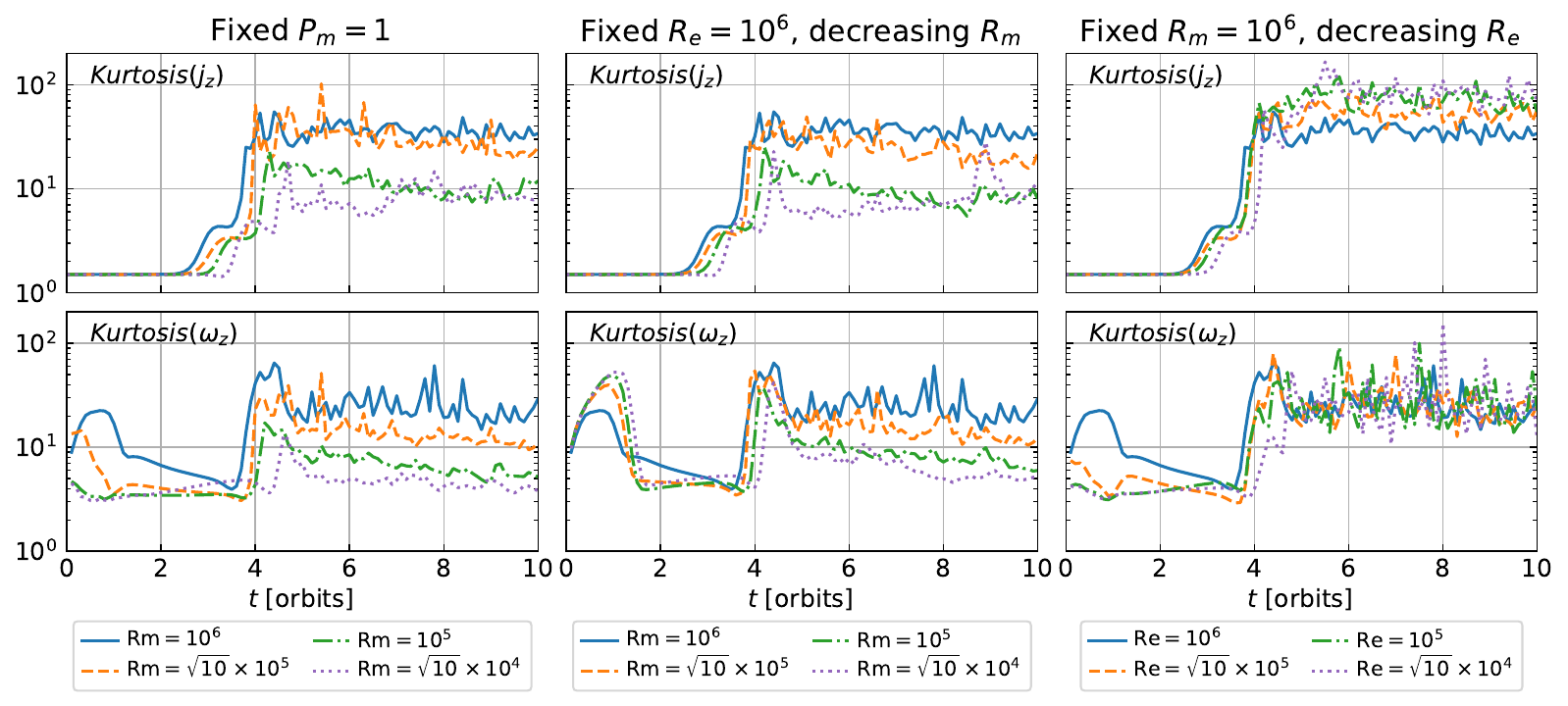}
\par\end{centering}
\caption{Time evolution of the $J_{z}$ and $\omega_{z}$ kurtoses
from selected runs. The three columns correspond to different run
sets with fixed $\mathrm{Pm}=1$, fixed $\mathrm{Re}=10^6$, and fixed $\mathrm{Rm}=10^6$,
respectively. Colors and line styles match the corresponding sequences
in Figure~\ref{fig:alpha-vs-time}.}\label{fig:kurtosis-history}
\end{figure*}

Figure~\ref{fig:kurtosis-history} shows the time evolution of the
kurtoses of $J_{z}$ and $\omega_{z}$ for selected runs. Here
the kurtosis of a variable $g$ is defined as
$\left<\left(g-\bar{g}\right)^{4}\right>/\left<\left(g-\bar{g}\right)^{2}\right>^{2}$,
where $\bar{g}$ is its mean value. A normal distribution has a kurtosis
of 3, and higher kurtosis indicates heavier tails and therefore a
greater probability of extreme values.

The three columns correspond to run sets with fixed $\mathrm{Pm}=1$, fixed
$\mathrm{Re}=10^6$, and fixed $\mathrm{Rm}=10^6$, respectively. The first two
columns show broadly similar kurtosis trends across the two run sets.
Most runs maintain high $\omega_{z}$ kurtosis, except for the most
resistive cases with the lowest $\mathrm{Rm}=\sqrt{10}\times10^4$, where
the vorticity kurtosis falls close to the Gaussian value. In contrast,
all runs retain high $J_{z}$ kurtosis, indicating that current sheets
remain intermittent even when strong vortices are more effectively
suppressed.
In the baseline Run 1, both $J_{z}$ and $\omega_{z}$ reach large
kurtosis values, indicating the presence of intense current sheets
and vortices. At later times, the vorticity kurtosis decreases but
remains high, whereas the current-density kurtosis also remains elevated,
indicating continued intermittency in the current density.
At fixed high $\mathrm{Rm}$, the vorticity kurtosis changes little over
the viscosity scan. Kurtosis is normalized by the variance squared, so
a reduction in vorticity amplitude need not reduce it. Persistent
localized vorticity near reconnecting sheets may help explain this
behavior; these statistics alone do not determine the viscous cutoff.

\section{Component-wise Energy Spectra}\label{app:spectra}

\begin{figure*}
\begin{centering}
\includegraphics[width=1\textwidth]{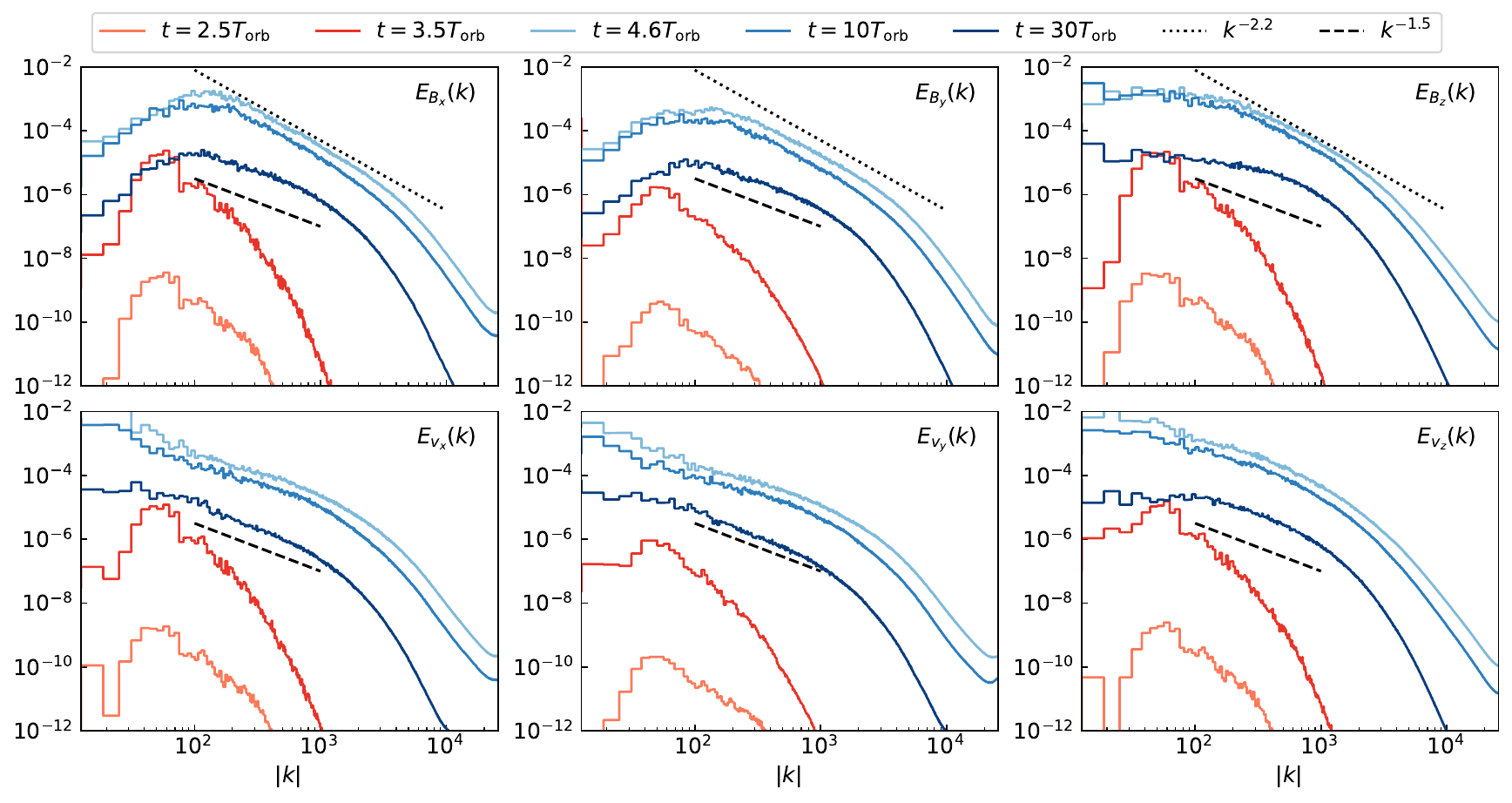}
\par\end{centering}
\caption{Component-wise energy spectra from the baseline Run 1
($\mathrm{Rm}=\mathrm{Re}=10^6$, $\mathrm{Pm}=1$), sampled at $t=2.5$, $3.5$,
$4.6$, $10$, and $30$ orbits. Frames and colors match
Figure~\ref{fig:energy-spectra}(a). The first two samples precede channel
disruption, the third samples the disruption, and the final two follow
its later evolution. Dashed straight lines show reference power laws
with the indicated slopes.}\label{fig:energy-spectra-components}
\end{figure*}

The main text shows the radial magnetic component, which is most directly
connected to the transport and tearing modes discussed here. For completeness,
Figure~\ref{fig:energy-spectra-components} shows all three magnetic and
velocity components at the same five frames as
Figure~\ref{fig:energy-spectra}(a): $t=2.5$, $3.5$, $4.6$, $10$, and $30$
orbits. These span the pre-disruption evolution, channel disruption, and
later decay. The components are shown separately because the shearing-box
configuration is anisotropic: $B_x$ and $v_x$ are radial, $B_y$ and $v_y$
are vertical, and $B_z$ and $v_z$ are azimuthal.

\bibliography{bib}{}
\bibliographystyle{aasjournalv7}

\end{document}